\documentclass{aa}
\usepackage{graphicx}
\usepackage{amsmath,amssymb}
\usepackage{txfonts}
\usepackage{natbib}
\usepackage{longtable,booktabs,array,multirow}
\usepackage[utf8]{inputenc}
\usepackage[T1]{fontenc}
\begin{document}
\title{Early $^3$He arrival in a gradual solar energetic particle event linked to distinct impulsive origins and magnetic connectivity}
\author{S. T. Hart\inst{1} \and G. C. Ho\inst{1,2} \and R. C. Allen\inst{1} \and R. Bu\v{c}\'{i}k\inst{1} \and G. M. Mason\inst{1} \and N. Gonzales\inst{2,1} \and A. Kouloumvakos\inst{3} \and M. I. Desai\inst{1,2} \and M. A. Dayeh\inst{1,2} \and M. J. Starkey\inst{1} \and M. H. Walker\inst{4} \and S. C. Davis\inst{2,1} \and P. S. Pathare\inst{2,1} \and F. N. Minta\inst{2,1}}
\institute{Southwest Research Institute, San Antonio, TX 78238, USA \and The University of Texas at San Antonio, San Antonio, TX 78249, USA \and Applied Physics Laboratory, Johns Hopkins University, Laurel, MD 20723, USA \and U.S. Naval Research Laboratory, Washington, DC 20375, USA}
\date{Received ... / Accepted ...}
\abstract{On May 16, 2025, Solar Orbiter, located 0.76 AU from the Sun, observed an unusual gradual solar energetic particle (SEP) event characterized by (1) the early arrival of the rare isotope $^3$He and (2) exceptionally low heavy ion abundance ratios compared with typical gradual SEP events. Despite the earlier arrival of $^3$He, the energy-dependent onset times of all heavy ion species indicate a common velocity dispersion relationship. Solar observations reveal a nearly simultaneous extreme  ultraviolet (EUV) jet and coronal mass ejection (CME) within the same active region. Wang-Sheeley-Arge--ENLIL modeling indicates that these two source features originate from the same active region, but they are associated with different magnetic polarity sectors. We propose that Solar Orbiter's favorable connectivity to the jet enabled the early $^3$He arrival, while heliospheric current sheet-related transport may have delayed the arrival of the CME-associated SEPs. Though the event-integrated $^3$He/$^4$He is enhanced approximately 103 times solar wind abundances, the total Fe/O exhibited an anomalously low value of 0.044 $\pm$ 0.002 at 0.32 -- 0.45 MeV/nuc. The charge-to-mass-dependent spectral rollover energies are also unusually low, below \textasciitilde0.1 MeV/nuc for the heavy ions. Thus, the observed heavy ion depletion can be simply explained by rigidity-dependent acceleration and transport without requiring an intrinsically depleted heavy ion seed population. Finally, magnetograms of the EUV jet's source region show a relatively weak photospheric magnetic field near the jet source, potentially consistent with conditions favoring selective $^3$He acceleration. Such a population could supply substantial $^3$He seed material to a CME-driven shock while contributing relatively few heavy ions.}

\titlerunning{Early $^3$He arrival in a gradual SEP event}
\authorrunning{Hart et al.}
\maketitle
\nolinenumbers
\section{Introduction}

The origins of solar energetic particles (SEPs) have been a longstanding debate in heliophysics. As coronal mass ejections (CMEs) travel through the solar corona, they drive interplanetary shock waves that can efficiently accelerate upstream material to several tens of MeV \citep{Reames1999Particle,Desai2016SPECTRAL} and, in extreme cases, to several GeV \citep{Mewaldt2012Energy}. However, two key observations suggest that ambient solar wind acceleration alone cannot account for the observed properties of gradual SEP populations. First, the compositional variability of the suprathermal and SEP populations is greater than that of the solar wind \citep{Mason2005Energetic}. Second, there are considerable event-to-event SEP intensity variations as well as spectral variations even when the associated CMEs exhibit broadly similar characteristics \citep{Kahler2001correlation,Tylka2005Shock}. These observations suggest a highly variable, preexisting suprathermal ion population in the solar corona and interplanetary medium that can serve as seed material for subsequent reacceleration by passing interplanetary shocks (see \citealp{Desai2003Evidence,Tylka2005Shock,Cohen20262024} and references therein).

The source of the suprathermal population is itself not well understood. Previous studies suggest that the suprathermal population is ubiquitous in the inner heliosphere, with varying intensity but a characteristic \(v^{- 5}\) spectral form \citep{Fisk2006Common} which is attributed to persistent solar processes such as magnetic reconnection \citep{Drake2013POWER,Zank2014PARTICLE} and large magnetic field gradients in quasi-separatrix layers \citep{Schwadron2026Energetic}. Alternatively, the suprathermal composition exhibits a clear solar cycle dependence \citep{Dayeh2017Origin,Alterman2023Solar} suggesting the suprathermal population may also comprise remnant material from previous solar transient events such as solar flares \citep{Desai2003Evidence}, corotating interaction regions \citep{Wijsen2023On}, and other shock-driven events \citep{Desai2004Spectral, Alterman2023Solar}. Other studies suggest that interstellar pickup ions, particularly He\textsuperscript{+}, could potentially play an important role in the total intensities of energetic He during large SEP events (\citealp{Chotoo2000suprathermal,Giacalone2002Particle,Giacalone2010Acceleration}; Desai et al. 2026). Overall, there are likely multiple suprathermal sources in the heliosphere that can contribute to SEP events to varying degrees of importance.

One of the primary sources of the heavy ion suprathermal population in the inner heliosphere is the remnant population of \textsuperscript{3}He-rich impulsive SEP events. \textsuperscript{3}He-rich events are reconnection-driven SEP events originating in the lower corona \citep{Wang2006Coronal,Nitta2015SOLAR, Nitta2023Solar} that are enriched in \textsuperscript{3}He/\textsuperscript{4}He up to 1,000 times solar wind abundances \citep{Gloeckler1998Measurement}. These events are also characterized by substantial heavy ion enrichments of Ne/O -- Fe/O up to 10 times coronal values \citep{Mason2004Abundances}. Their frequency during solar maximum is relatively high, with hundreds observed by a single observer every solar cycle, and they produce sufficiently high suprathermal intensities to be regularly observed at 1 AU (see surveys from \citealp{Reames1999Particle,Hart2022Statistical,Kouloumvakos2025Solar,Koberle2026Determination}). Furthermore, pitch-angle scattering causes many flare-accelerated suprathermal ions to remain within a few tenths of an AU from the Sun for two days after injection \citep{Giacalone2000Small}. The remnant suprathermal populations from \textsuperscript{3}He-rich SEP events, therefore, appear readily available and primed for subsequent shock acceleration, and indeed there are many such cases of enriched \textsuperscript{3}He/\textsuperscript{4}He and Fe/O in shock-associated SEP events \citep{Cohen2005Heavy,Desai2006Heavy,Petrosian2012Stochastic,Bucik2023first,Hart2024Spectral,Shmies2026Early}. In a recent study, \citet{Bucik2025Helium} report that many \textsuperscript{3}He-enriched gradual SEP events are associated with simultaneous CME eruptions and extreme ultraviolet (EUV) jets, a remote signature of \textsuperscript{3}He-rich impulsive events (see \citealp{Bucik20203He} for review). Nevertheless, the extent to which impulsive seed material contributes directly to gradual SEP events and how their injection and transport influence the observed temporal and compositional signatures remain poorly constrained.

In this study, we investigate a gradual SEP event observed by Solar Orbiter (SO) on May 16, 2025. Spacecraft ephemerides are shown in Fig. 1. Associated with a nearly simultaneous type III radio burst, EUV jet-like brightening, and filament eruption (as in \citealp{Bucik2025Helium}), this event exhibits two unusual characteristics. First, the energetic \textsuperscript{3}He arrives several hours before all other ion species, suggesting differences in the SEP injection and/or transport processes involved. Second, this event exhibits an unusual composition that is exceptionally enriched in \textsuperscript{3}He but also exceptionally poor in heavy ions compared to typical SEP events. In fact, the Fe/O abundance ratio in this event is among the lowest ever reported for gradual SEP events, whereas the \textsuperscript{3}He/\textsuperscript{4}He ratio is among the highest ever reported (see \citealp{Desai2006Heavy,Bucik2025Helium}). We examine the remote and in situ properties of this event to determine the physical mechanisms responsible for the early \textsuperscript{3}He arrival and the low heavy ion relative abundances. Our analysis suggests that the heliospheric current sheet (HCS) likely inhibited cross-field transport of the gradual SEP population, delaying its arrival at SO. In contrast, the EUV jet appears to originate on the same side of the HCS as SO, providing a more favorable connection for early \textsuperscript{3}He arrival. Finally, we investigate the apparent absence of other ion species during the early \textsuperscript{3}He phase and discuss the implications of the depleted Fe/O abundances despite the apparent contributions from impulsive seed material.

\begin{figure}[t]
\centering
\includegraphics[width=\columnwidth]{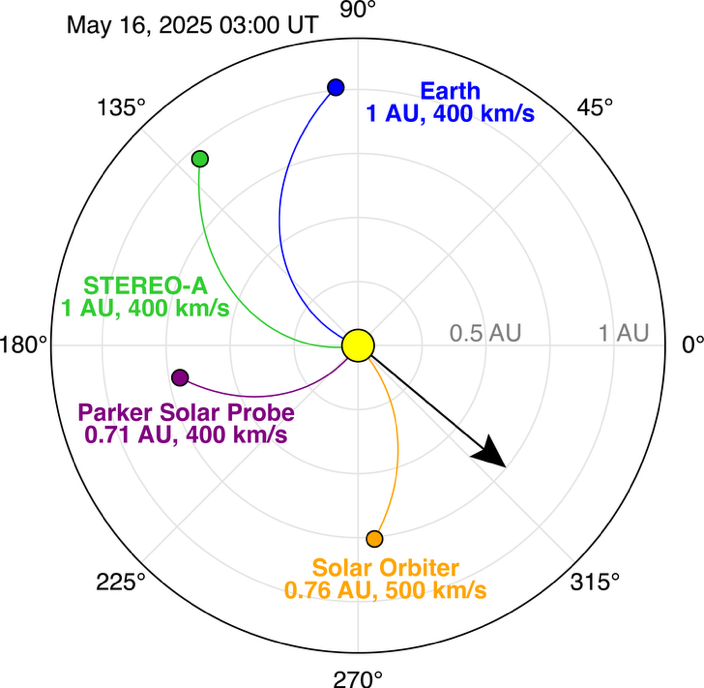}
\caption{Spacecraft locations on May 16, 2025, 03:00 UT in Carrington coordinates. The heliocentric distance and solar wind speed used to derive the ideal Parker spiral are also shown. The black arrow indicates source longitude.}
\label{fig:1}
\end{figure}

\section{Data and instrumentation}

Our study uses energetic particle data from the Suprathermal Ion Spectrograph (SIS) sensor, part of the Energetic Particle Detector suite \citep{Rodriguez2020Energetic} on board SO. The SIS measures incident ion mass and energy between 0.04 and 10 MeV/nuc capable of resolving \textsuperscript{3}He -- Fe. The SIS comprises two telescopes, SIS-A and SIS-B. SIS-A and SIS-B are nominally oriented 30$^\circ$ and 160$^\circ$ from the Sun, respectively, with both viewing directions oriented toward the direction of spacecraft motion. The SIS telescope viewing directions are, however, subject to change during spacecraft roll maneuvers, which occurred during the observation period of interest. We verified that the observed abrupt changes in SEP intensities do not coincide with such maneuvers, and we interpret all observations to result from physical processes. For solar wind ion and Strahl electron measurements, we used the Proton Alpha System (PAS) and Electron Analyzer System (EAS) from the Solar Wind Analyzer (SWA; \citealp{Owen2020Solar}) suite. Interplanetary magnetic field (IMF) measurements were obtained from the SO magnetometer \citep{Horbury2020Solar}. We used EUV observations from the Extreme Ultraviolet Imager (EUI; \citealp{Rochus2020Solar}) and photospheric magnetic field measurements from the Polarimetric and Helioseismic Imager (PHI; \citealp{Solanki2020Polarimetric}), both on board SO. For CME characteristics, we used white-light images from the Large-Angle Spectroscopic Coronagraph (LASCO; \citealp{Brueckner1995Large}) on board the Solar and Heliospheric Observatory spacecraft (SOHO; \citealp{Domingo1995SOHO}).

\section{Event summary}

\begin{figure*}[t]
    \sidecaption
    \includegraphics[width=12cm]{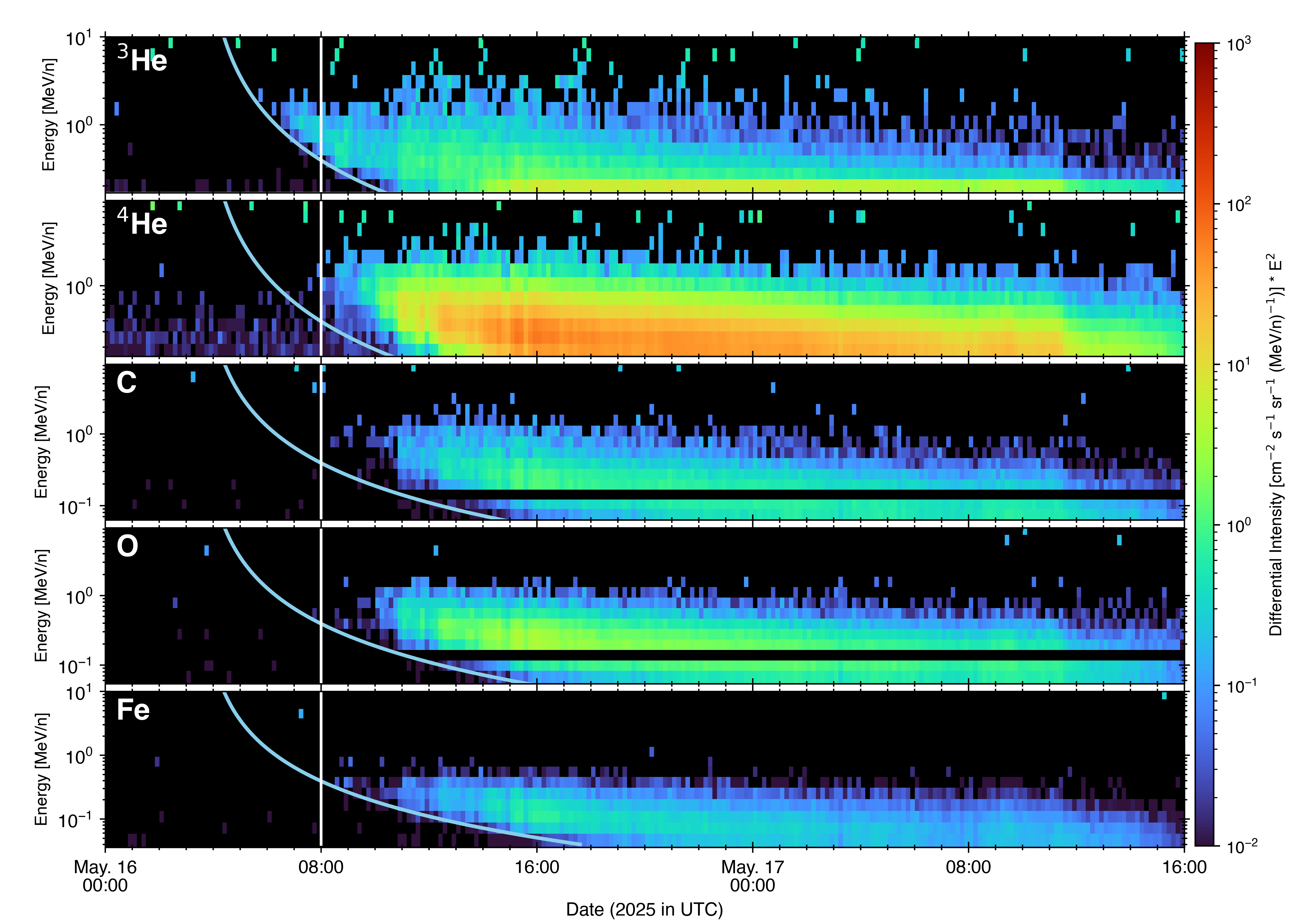}
    \caption{2D energy-time spectrograms of the May 16, 2025, heavy ion SEPs observed by SO/SIS. (a) \textsuperscript{3}He, (b) \textsuperscript{4}He, (c) C, (d) O, and (e) Fe. The blue curve shows the same energy dispersion profile in each panel. The solid white line marks the boundary when the \textsuperscript{3}He-only phase ends.}
    \label{fig:2}
\end{figure*}

Fig. 2 shows the 2D energy-time spectrograms of \textsuperscript{3}He, \textsuperscript{4}He, C, O, and Fe using publicly available SO/SIS data between May 16, 2025, 00:00 UT -- May 17, 2025, 16:00 UT. All panels share a common color scale. We also multiplied the differential fluxes by E\textsuperscript{2}, where E is energy-per-nucleon to reduce the visual influence of the energy spectra. We divide this SEP event into two intervals. During the first interval (04:00 -- 08:00 UT on May 16), \textsuperscript{3}He alone exhibits a clear dispersive enhancement, while no corresponding enhancements are seen in any of the other heavy ion species. The best-fit velocity dispersion curve, described in Sect. 4.1, is overlaid in light blue in each panel. \textsuperscript{4}He background is present due to a preceding transient event, but there is no discernible \textsuperscript{4}He intensity enhancement during this first interval. We refer to this period as the \textsuperscript{3}He-only period throughout the text. The second interval (May 16, 08:00 -- 17, 16:00 UT) is characterized by the arrival of the remaining heavy ion species through the end of the decay phase. The \textsuperscript{4}He intensity increase is initially nondispersive, with roughly the same arrival times between 0.5 -- 3 MeV/nuc. Following this initial nondispersive enhancement, its velocity dispersion is reasonably aligned with that of \textsuperscript{3}He (blue curve). Enhancements in C, O, and Fe intensities are also observed, and they also follow a common velocity dispersion with \textsuperscript{3}He and \textsuperscript{4}He. Over the next three hours after the initial \textsuperscript{4}He - Fe arrival, intensities rise roughly an additional order of magnitude. Afterward, the temporal evolution of all species becomes broadly consistent through the decay phase, which lasts approximately 24 hours.

\section{Methodology}

\subsection{SEP timing analysis}

\textsuperscript{3}He-rich SEP events are frequently observed in the hours to days preceding large gradual SEP events \citep{Bucik2025Helium,Shmies2026Early}. The early \textsuperscript{3}He enhancement could originate from a preceding, independent solar transient event. To investigate whether these populations are temporally associated, we compared the energy-dependent onset times of each species to determine whether they are consistent with a common solar release time, as qualitatively suggested in Fig. 2. We quantified this relationship in Fig. 3 using individual ion detections recorded in SO/SIS pulse-height analysis (PHA) data. The Fe (45 -- 80 amu), O (15 -- 18 amu), \textsuperscript{4}He (3.5 -- 5), and \textsuperscript{3}He (2.6 -- 3.4) detections are colored green, orange, blue, and red, respectively. To determine the onset times, we divided the measurements into logarithmically spaced energy bins, with successive bin boundaries separated by a factor of \(\sqrt{2}\). For each energy bin, we calculated the mean and standard deviation of the PHA count rates over a three-hour preevent background interval (shaded region). We then examined the subsequent count rates at ten-minute cadence and identified the onset as the first interval in which the count rate exceeds the background mean by three standard deviations for four consecutive intervals. The four consecutive interval requirement minimizes false identification of isolated statistical fluctuations as SEP onsets.

The resulting energy-dependent onset times are shown as circles in Fig. 3, with colors corresponding to their respective ion species. Although \textsuperscript{3}He arrives earlier than the other species during the \textsuperscript{3}He-only phase, the later-arriving ions follow approximately the same velocity dispersion profile, consistent with a common solar release. Combining the onsets of all species, we performed a linear least-squares regression of inverse particle velocity versus onset time. The inverse slope provides the effective SEP propagation path length. From the fit, we found a path length of \(L_{OBS} = 0.93 \pm 0.05\ AU\). Given the heliocentric distance of SO at 0.76 AU and the observed solar wind proton speed of v\textsubscript{p} \textasciitilde{} 500 km/s, this exceeds the nominal Parker spiral length (\(L_{PS} = 0.81\ AU\)), reflecting the effects of interplanetary transport or deviations from the ideal magnetic field geometry. Nevertheless, mildly elongated path lengths are typical for SEP events (see \citealp{Huttunen2005Proton,Kouloumvakos2015Properties,Wimmer2023Unusually,Hart2026Sunward}). The best fit to the dispersion profile also yields an ion injection time of May 16, 2025, 03:35 $\pm$ 00:04 UT, approximately 14 minutes after the onset of a large type III radio burst at 03:21 UT, corrected for light travel time. Energetic ion injection times are often delayed relative to type III bursts by several minutes up to several hours (\citealp{Wang2016Injection, Mitchell2025Delay, Shmies2026Early}). Therefore, the 14-minute injection delay observed here is well within the typical observed delay times.

Having established that the \textsuperscript{3}He and heavy ion velocity dispersion profiles share a common solar release time, several questions arise. First, we consider why \textsuperscript{3}He exhibits an early dispersive signature before the arrival of the other heavy ions. Conversely, we investigate what physical mechanism(s) delay the arrival of \textsuperscript{4}He -- Fe but not \textsuperscript{3}He. If the observed heavy ions originated from a single injection, the distinct early arrival of \textsuperscript{3}He would be difficult to reconcile with diffusive processes, thus pointing to two separate, but simultaneous injections. However, all species also share a common decay profile, indicative of a shared acceleration and transport history \citep{Mason1999TSUP}. We analyze whether the observed SEPs are an admixture of two separate transient events, or if is this a single, impulsively seeded transient event.

\begin{figure}[t]
\centering
\includegraphics[width=\columnwidth]{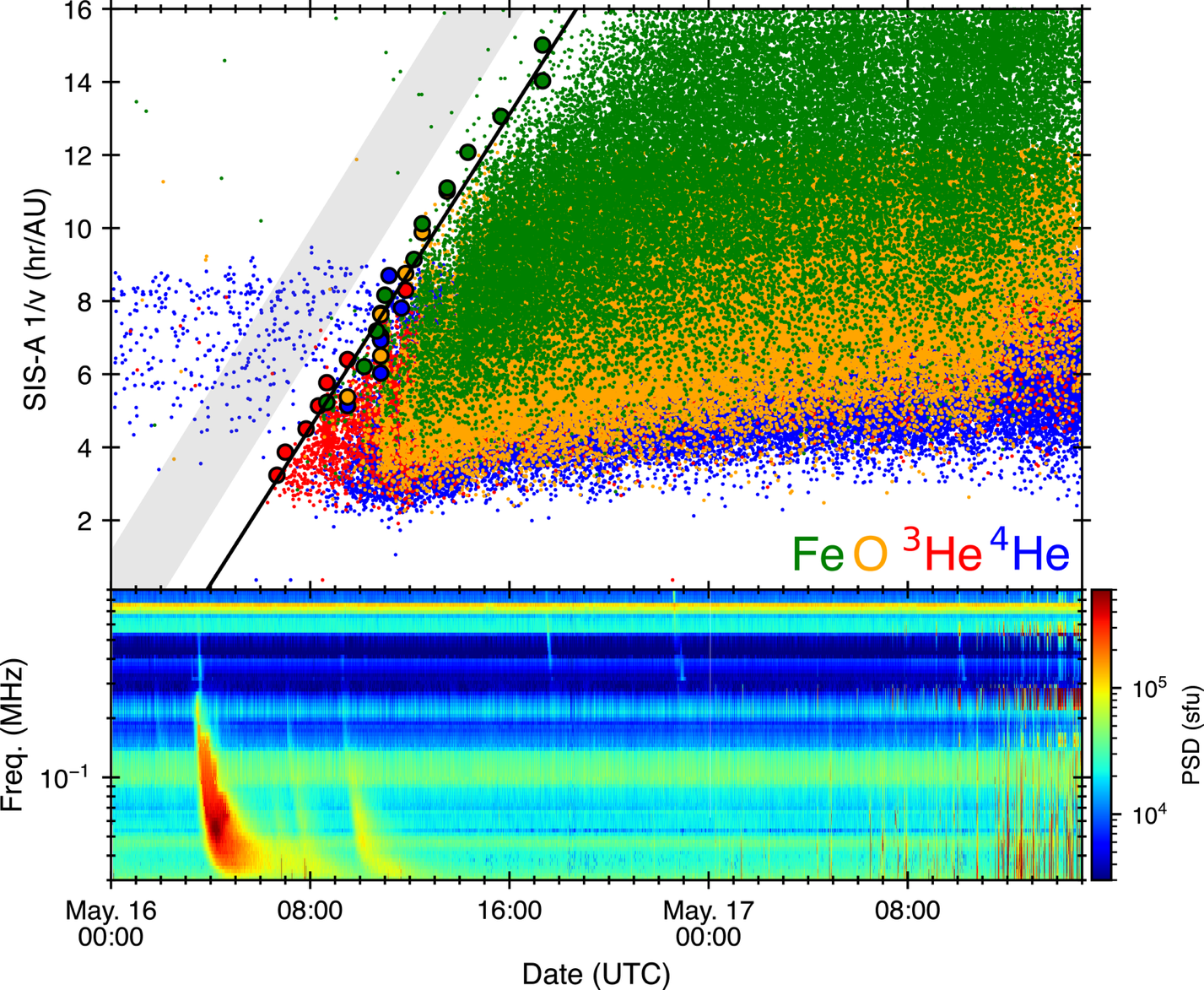}
\caption{Top: Scatter plot of SIS-A PHA ion detections: Fe (green), O (orange), \textsuperscript{3}He (red), and \textsuperscript{4}He (blue). The thick circles represent the identified onset times matching color to each species. The gray highlighted region denotes the preevent background used to determine onset times. Bottom: SO/RPW radio power spectrograms. The large type III radio burst occurs at 03:21 UT accounting for light travel time.}
\label{fig:3}
\end{figure}

\subsection{Solar source evolution}

To answer these questions, we utilize remote observations of the solar source to help distinguish the SEP origins. Fig. 4 shows SO/FSI 174\AA{} images capturing the source active region at the time of the solar eruption(s). This image sequence is also made into a video, and the reader is encouraged to watch the full video. Prior to the eruption (02:30 -- 03:00 UT), FSI observes a cold filament slowly rising above the lower corona (Fig. 4a), which often precedes CME eruptions \citep{Zhang2001On,Green2018Origin}. The filament then quickly accelerates upward (03:00 -- 03:30 UT), signaling the onset of the associated CME eruption that likely sources the associated gradual SEPs observed by SIS. This CME is observed directly by SOHO/LASCO C2 off the eastern limb of the Sun (from Earth's perspective) with a 23$^\circ$ half-angle, and a leading-edge speed of 617 km/s. These values, however, are rather uncertain due to the poor viewing geometry of L1 during this period.

At approximately the same time (03:30 UT), an EUV brightening appears near one of the filament's coronal anchors (Fig. 4b). Recall, EUV jet-like brightenings are a common remote feature associated with \textsuperscript{3}He-rich SEP events \citep{Nitta2015SOLAR,Bucik20203He}. This EUV feature appears to be a sympathetic response to the erupting filament \citep{Moon2002Statistical}. Notably, its onset coincides with the type III radio burst, a remote signature of energetic particle release into interplanetary space. Because SO is near aphelion during this event, we were unable to analyze the fine structure of the EUV brightening with FSI. The total duration of the brightening lasts \textasciitilde40 minutes and may be classified as a blowout jet, but this classification is tentative. Overall, we find that the solar source exhibits both a rising filament eruption and an EUV jet-like brightening, the former commonly associated with CME-driven gradual SEP events, and the latter with \textsuperscript{3}He-rich impulsive SEP events. Based on these observations, the source of the \textsuperscript{3}He-rich SEPs is distinct from that of the gradual SEPs, providing a possible explanation for the early \textsuperscript{3}He arrival.

\begin{figure*}[t]
    \sidecaption
    \includegraphics[width=12cm]{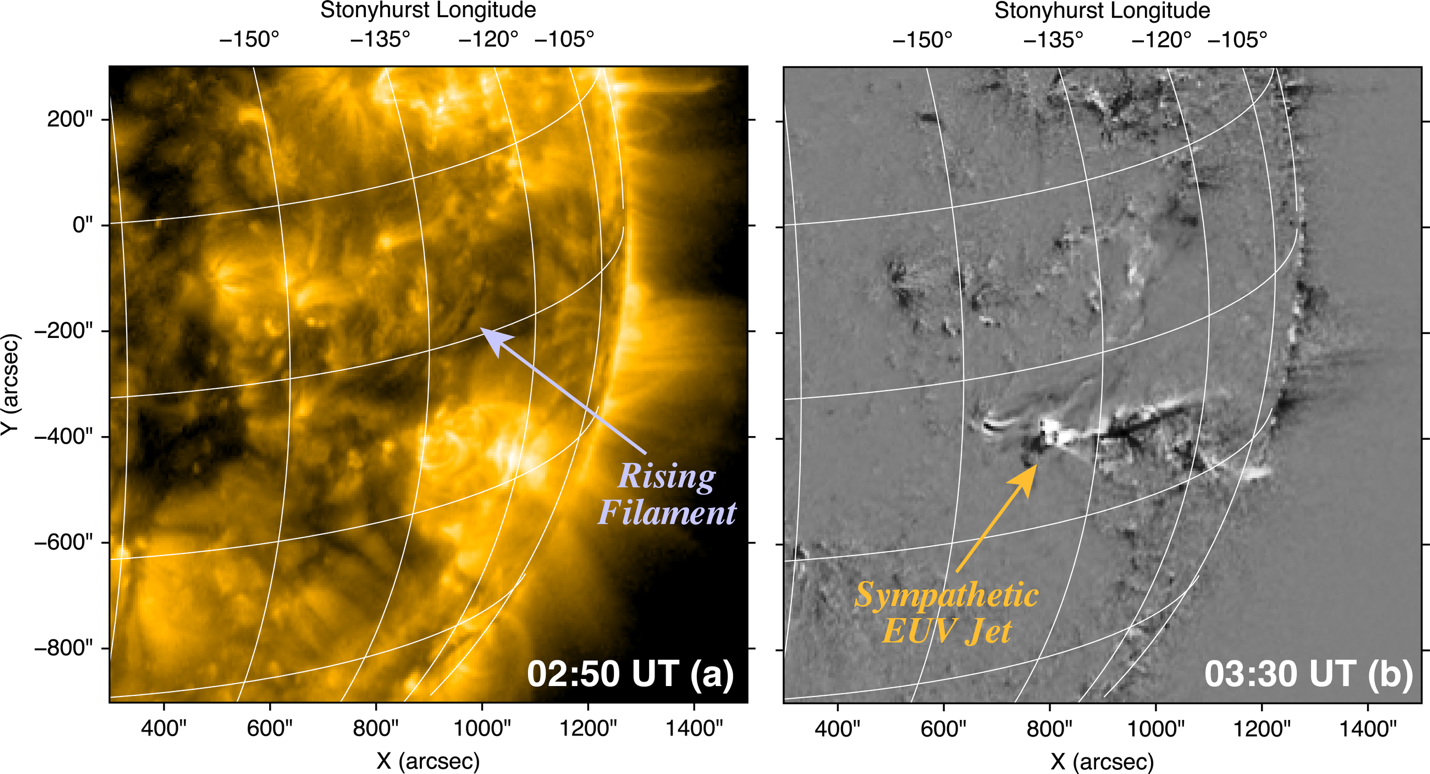}
    \caption{Remote observations of the source region producing the May 16, 2025 SEP event. (a) SO/FSI 174\AA{} image at 02:50 UT prior to the solar eruption. (b) SO/FSI 174\AA{} ten-minute difference image at 03:30 UT showing the sympathetic EUV jet-like brightening. A video of this eruption is available.}
    \label{fig:4}
\end{figure*}

In a survey of 15 \textsuperscript{3}He-enriched gradual SEP events and their solar sources, \citet{Bucik2025Helium} report that 60\% of the CME eruptions were associated with quasi-simultaneous EUV jets within the same active region. The authors conclude that these remote observations support a scenario in which impulsive SEPs associated with EUV jets are injected into and reaccelerated by subsequent CME-driven shocks. Our solar source analysis presents the same scenario, but it remains unclear why the energetic \textsuperscript{3}He arrived earlier than the other ion species. Among the events presented by \citet{Bucik2025Helium}, we find no comparably clear examples of isolated, early \textsuperscript{3}He arrival as in the case of the May 16, 2025 SEP event. Importantly, though the EUV jet and CME eruption originate from the same active region in this scenario, their source locations are spatially distinct from one another, and consequently the spatial origin of the \textsuperscript{3}He-rich SEPs is distinct from that of the shock-accelerated SEPs. Thus, the two separate SEP sources access different field lines, leading to differences in magnetic connectivity between respective acceleration regions and the heliospheric observer.

We modeled the propagation of the May 16, 2025 CME using the Wang-Sheeley-Arge-(WSA)-ENLIL+Cone heliospheric model through a Runs-on-Request simulation performed by the NASA Community Coordinated Modeling Center (CCMC). The simulation used ENLIL version 2.8f \citep{Odstrcil2003Modeling} coupled to the WSA \citep{Arge2000Improvement} coronal model version 5.4. The photospheric field was specified using the zero-point-corrected GONG synoptic magnetogram for Carrington rotation 2297, with the coronal observation date set to May 16, 2025 at 00:00 UT. The single input CME was introduced to the simulation at the ENLIL inner boundary of 21.5 R\textsubscript{$\odot$} at 09:37 UT. The input CME has a leading-edge speed of 617 km/s, 23$^\circ$ half-angle, and a launch angle of 20$^\circ$ latitude and $-$95$^\circ$ longitude in HEEQ coordinates. The simulation results are publicly available here \footnote{\url{https://ccmc.gsfc.nasa.gov/ror/results/viewrun.php?runnumber=Samuel_Hart_092526_SH_1}}.

A snapshot of this modeled CME is shown in Fig. 5a. The modeled CME launches just ahead of the polarity inversion line (PIL) in the solar corona, and it propagates into the heliosphere on the positive polarity side of the HCS, opposite to that of SO (green square labeled SOLO). By contrast, the EUV jet originates on the negative polarity side of the HCS. The energetic \textsuperscript{3}He associated with the EUV jet therefore has more favorable magnetic connectivity to SO, as both occupy the same magnetic polarity sector, while the CME-associated SEPs are injected onto opposite polarity field lines and may need to diffuse across the HCS to be observed at SO. We provide an illustration of this scenario in Fig. 5b. While particle drift along the HCS can transport SEPs over widespread longitudes, transport across the HCS can be inhibited under certain conditions \citep{Battarbee2017Solar,Han2026Solar}, potentially contributing to the delayed arrival of the CME-associated SEP population at SO. We emphasize two limitations to this model run: First, the cone CME representation does not resolve the detailed magnetic structure of the erupting flux rope and therefore cannot determine the precise location of particle acceleration. Second, the modeled CME characteristics are derived from SOHO/LASCO observations obtained from the Sun-Earth L1 point, where the eruption originates behind the eastern limb, introducing uncertainty in the inferred CME angular width and launch angle.

\begin{figure*}[t]
    \centering
    \includegraphics[width=0.9\textwidth]{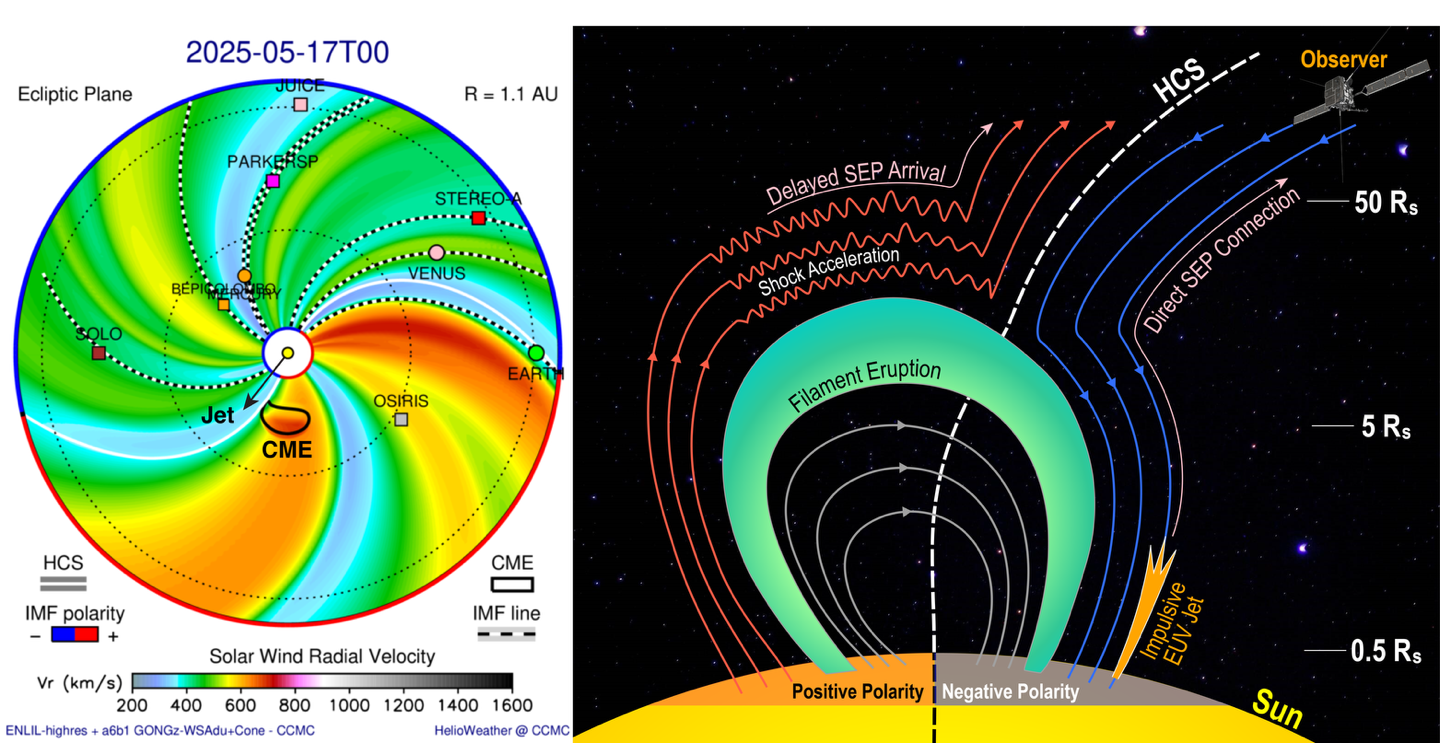}
    \caption{(a) WSA-ENLIL+Cone CME simulation of the May 16, 2025 CME with the launch angle of the EUV jet. Despite the similar launch angles, the jet and CME are injected onto opposite polarities of the HCS. (b) Cartoon illustration of the model results. The filament erupts on the polarity inversion line, but the shock acceleration occurs on the positive polarity field lines, while the EUV jet injects \textsuperscript{3}He-rich SEPs onto negative polarity field lines.}
    \label{fig:5}
\end{figure*}

\subsection{Plasma and IMF properties}

Fig. 6 presents the in situ solar wind plasma and IMF properties at SO during the SEP event. We focus on the initial dispersive phase from May 16, 2025, 02:00 -- 16:00 UT. Fig. 6a and 6b show the IMF magnitude and vector components, respectively. Due to the suspected influence from the HCS on the SEP arrival times, we tracked the B\textsubscript{R} polarity with a gray and white background. Positive polarity (gray) is defined by B\textsubscript{R} \textgreater{} 0, and negative polarity (white) is defined by B\textsubscript{R} \textless{} 0. Fig. 6c and 6d show $B_{\theta}$ and $B_{\phi}$, respectively. Fig. 6e shows the 30-minute averaged SIS-A/SIS-B flux ratios of \textsuperscript{3}He and \textsuperscript{4}He at 0.6 -- 0.85 MeV/nuc. Fig. 6f shows the solar wind density and velocity. Fig. 6g shows the solar wind cross helicity and residual energy over a 20-minute-averaged interval. Finally, Fig. 6h shows the 2D time series pitch-angle distributions of the 92.3 eV Strahl electrons. The vertical dashed line marks the same onset of the non-\textsuperscript{3}He species as in Fig. 2, and the vertical red lines indicate times when \textgreater30$^\circ$ IMF rotations are observed near the boundary.

\begin{figure}[t]
\centering
\includegraphics[width=\columnwidth]{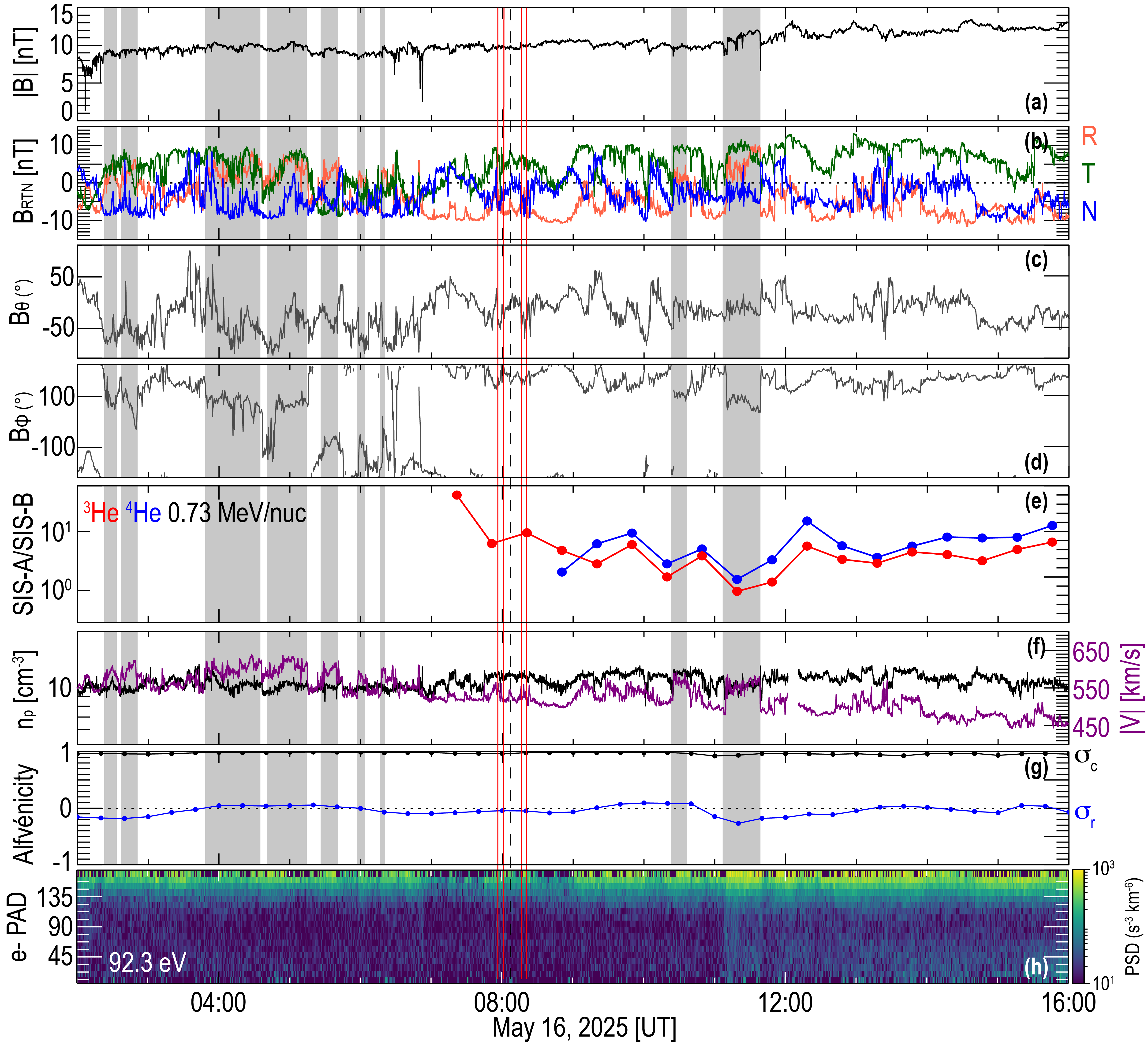}
\caption{(a) IMF magnitude. The gray/white background represents positive/negative polarity.  (b) IMF vector components. (c) IMF \(B_{\theta}\). (d) IMF \(B_{\phi}\). (e) SIS-A/SIS-B intensity ratios at 0.736 MeV/nuc. (f) solar wind plasma density and speed. (g) solar wind cross helicity (\(\sigma_{C}\), black) and residual energy (\(\sigma_{r}\), blue). (h) Strahl electron 2D time series pitch-angle distributions. The dashed black line is the boundary from Sect. 3. The red lines represent identified IMF rotations near the boundary.}
\label{fig:6}
\end{figure}

\begin{figure*}[t]
    \sidecaption
    \includegraphics[width=12cm]{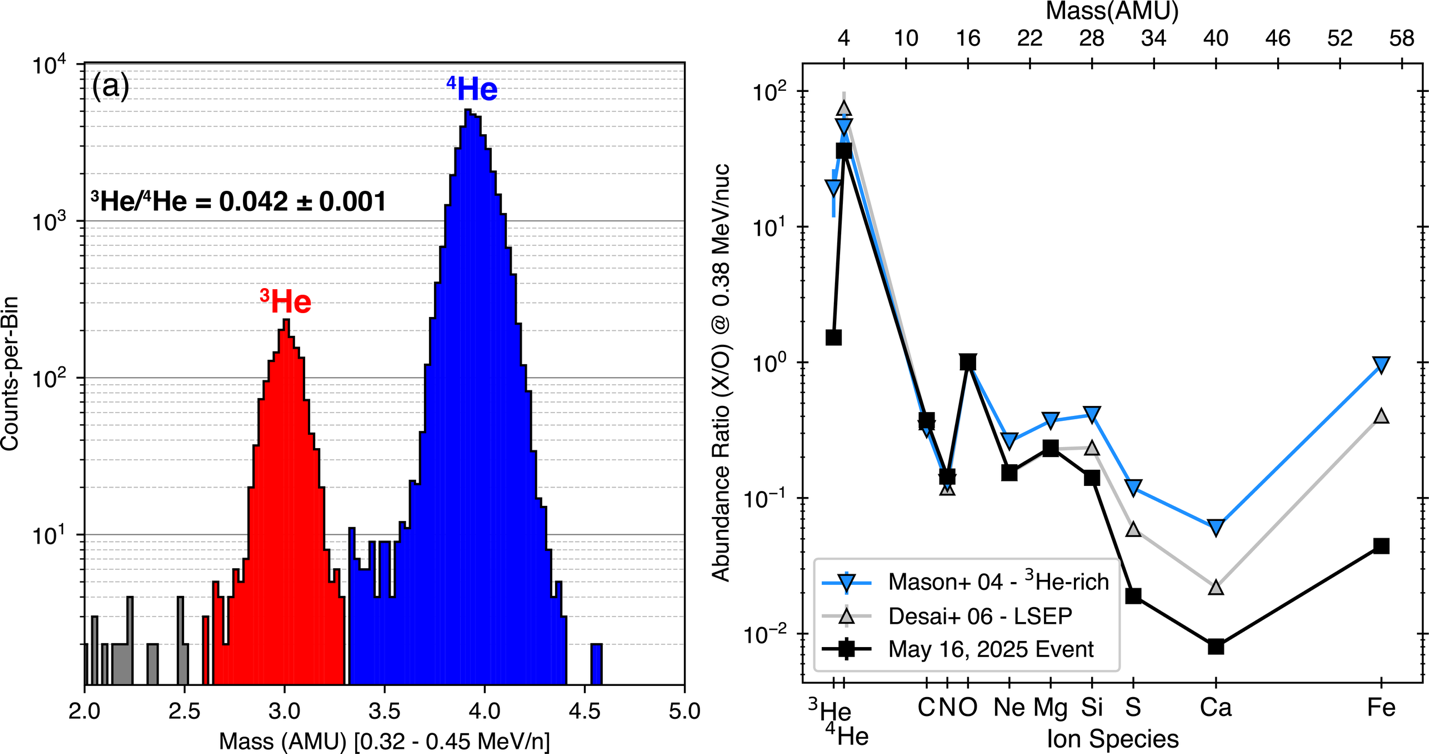}
    \caption{(a) 1D 2 -- 5 amu mass histogram showing the \textsuperscript{3}He (red) and \textsuperscript{4}He (blue) peaks at 0.32 -- 0.45 MeV/nuc. The low-mass background is shown in gray. (b) Elemental abundances relative to O for the event in this study (black square), survey-averaged \textsuperscript{3}He-rich SEP events (inverted blue triangles), and survey-averaged large, gradual SEP events (silver triangles). We include \textsuperscript{3}He/O for the May 16, 2025 event and the survey-averaged \textsuperscript{3}He-rich SEP events.}
    \label{fig:7}
\end{figure*}

Overall, the local IMF is quite complex. Numerous B\textsubscript{R} polarity reversals in the radial IMF are observed, although none are accompanied by a corresponding reversal in the electron Strahl pitch-angle distribution. There are notably no polarity reversals at or around 08:00 UT when the \textsuperscript{4}He -- Fe SEPs first arrive. The absence of corresponding Strahl reversals throughout this period indicates these B\textsubscript{R} inversions are not associated with HCS crossings. Rather, these reversals are likely localized magnetic structures caused by interchange reconnection with helmet streamers and pseudostreamers in the corona \citep{Crooker2004Large,Owens2013Solar}. After the SEP onset, we observed two polarity reversals that coincide with decreases in the SIS-A/SIS-B flux ratios of both \textsuperscript{3}He and \textsuperscript{4}He, suggesting that the SEPs reverse streaming direction along with the B\textsubscript{R} folds. Just after 08:00 UT, when we observed the first \textsuperscript{4}He -- Fe SEPs, we measured four field rotations within 20 minutes from the SEP boundary, seen clearest in Figs. 6c and 6d. Throughout much of this interval, the normalized cross helicity remains close to +1, accompanied by residual energy near zero, indicating strongly Alfvénic fluctuations with approximate equipartition between kinetic and magnetic energy fluctuations \citep{DAmicis2021Solar} contrasting the reduced Alfvénicity frequently observed near HCS crossings \citep{Shi2022Influence,Alterman2025Cross,Ogasawara2026Resolving}. Overall, we cannot point to any particular solar wind plasma and/or IMF property that clearly accounts for the early dispersive \textsuperscript{3}He arrival relative to the other ion species.

\subsection{Composition and energy spectra}

We summarize the ion composition in Fig. 7. Fig. 7a shows the 2 -- 5 amu mass histogram from SO/SIS-A+B within the 0.32 -- 0.45 MeV/nuc energy range over the time interval May 16, 04:00 -- 17 16:00 UT. For each ion detection, SIS obtains two independent mass calculations. For this analysis, we required measured masses to agree within 5\%, thereby reducing noise from the tails of the \textsuperscript{3}He and \textsuperscript{4}He distributions. We chose the 3.3 amu mass bin to separate \textsuperscript{3}He from \textsuperscript{4}He, as it is the minimum of the distribution between the peaks. From the histogram, we obtained an abundance ratio of \textsuperscript{3}He/\textsuperscript{4}He = 0.042 $\pm$ 0.001, or 103 times solar wind abundances \citep{Gloeckler1998Measurement}. In addition to the event-integrated abundance ratios, we calculated \textsuperscript{3}He/\textsuperscript{4}He at multiple energies during the \textsuperscript{3}He-only phase (04:00 UT -- 08:00 UT) with the same method. Between 0.5 -- 5 MeV/nuc, SIS measured 109 \textsuperscript{3}He counts and 3 \textsuperscript{4}He counts, corresponding to a \textsuperscript{3}He/\textsuperscript{4}He = 36.3 $\pm$ 21.3. Between 0.75 -- 5 MeV/nuc, SIS measured 70 \textsuperscript{3}He counts and 0 \textsuperscript{4}He counts, so only a lower limit on the \textsuperscript{3}He/\textsuperscript{4}He can be set in this energy range.

Fig. 7b shows the event's \textsuperscript{3}He -- Fe abundances relative to O between 0.32 -- 0.45 MeV/nuc compared with relative abundances from surveys of large, gradual SEP events (\citealp{Desai2006Heavy}) and \textsuperscript{3}He-rich SEP events \citep{Mason2004Abundances}. The survey-averaged \textsuperscript{3}He/O was obtained by multiplying the average \textsuperscript{3}He/\textsuperscript{4}He by the average \textsuperscript{4}He/O, which are directly provided. The most striking feature of Fig. 7b is that our mixed event has an exceptionally low Si/O -- Fe/O compared with the typical gradual SEP event. In particular, the Fe/O abundance ratio is an order of magnitude lower than the typical ratio of gradual SEP events (Fe/O = 0.404) with a value of Fe/O = 0.044 $\pm$ 0.002. Despite the prominent injection of \textsuperscript{3}He-rich seed material, which typically also exhibits heavy ion enrichments, this event exhibits an anomalous depletion in Si -- Fe. In the \citet{Bucik2025Helium} survey of \textsuperscript{3}He-enriched gradual SEP events, the authors report a moderate correlation in \textsuperscript{3}He/\textsuperscript{4}He vs. Fe/O, driven by the jet-supplied events (see Fig. 5 in \citealp{Bucik2025Helium}), suggesting that injected impulsive seed material enriches both the \textsuperscript{3}He and Fe content of the reaccelerated population. The May 16, 2025 SEP event contrasts this abundance ratio trend, exhibiting well-above-average \textsuperscript{3}He enrichments but well-below-average Fe enrichments. This topic is further discussed in Sect. 5.

We also examined the energy spectra of the May 16, 2025 event and present the results in Fig. 8. In Fig. 8a, we show the energy spectra during the \textsuperscript{3}He-only phase, and the event-integrated spectra are shown in Fig. 8b and 8c. The \textsuperscript{3}He-only phase on May 16, 2025, from 04:00 -- 08:00 UT is compared with the preevent background spectra spanning 00:00 -- 04:00 UT on the same day, shown as dashed lines, excluding data points with fractional uncertainties exceeding 75\%. Nearly all the H and \textsuperscript{4}He signal during the \textsuperscript{3}He-only phase is remnant material from the preevent background. During the \textsuperscript{3}He-only phase, the peak \textsuperscript{3}He fluence occurs around 0.73 MeV/nuc because the dispersive phase of the event has not yet finished by 08:00 UT. As a result, the low-energy \textsuperscript{3}He (\textless{} 0.5 MeV/nuc) originating at the solar source jet has not yet arrived at the spacecraft, producing the sharp low-energy rollover in the observed \textsuperscript{3}He spectrum. To model this behavior, we generated a synthetic SEP event where, at each energy, the differential \textsuperscript{3}He flux, \(J_{0}(E)\), can be expressed by the step function around the energy-dependent ion arrival time, \(\tau(E)\):

\begin{equation}
J(E,t) =
\begin{cases}
0, & t < \tau(E) \\
J_0(E), & t > \tau(E)
\end{cases}
\quad ; \quad
\tau(E) = t_{\mathrm{Rel}} + \frac{L}{v},
\label{eq:flux_model}
\end{equation}

where \(L\) is the ion path length, \(t_{Rel}\) is the particle release time, and \(v\) is the particle speed. In this case, we used the best-fit path length of \(L_{OBS} = 0.93 \pm 0.05\ AU\) and ion injection time of May 16, 2025, 03:35 UT for \(t_{Rel}\) (see Sect. 4.1). We then required the total fluence energy spectra of the synthetic SEP event to match the total \textsuperscript{3}He fluence observed over the event interval, which is very well-described by a power law distribution of the form, \(F(E) = F_{0}E^{- \gamma}\), where \(F_{0}\) and \(\gamma\) are the fluence normalization and spectral index, respectively. Fitting the observed event-integrated \textsuperscript{3}He fluence spectrum in Fig. 8b yields \(F_{0} = 10567 \pm 1404\) and \(\gamma = 3.31 \pm 0.10\). Integrating Eq. (1) over the event duration, we obtained the energy-dependent normalization of the synthetic intensity:

\begin{equation}
J_0(E) = \frac{F_0 E^{-\gamma}}{t_{\mathrm{end}} - \tau(E)},
\label{eq:normalization}
\end{equation}

where \(t_{end}\) is the end of the full-event integration interval (May 17, 2025, 16:00 UT). The modeled spectrum during the \textsuperscript{3}He-only phase is consistent with the observed \textsuperscript{3}He fluence, particularly the low-energy rollover around 0.5 MeV/nuc, below which we no longer observe \textsuperscript{3}He.

\begin{figure*}[t]
\centering
\includegraphics[width=0.9\textwidth]{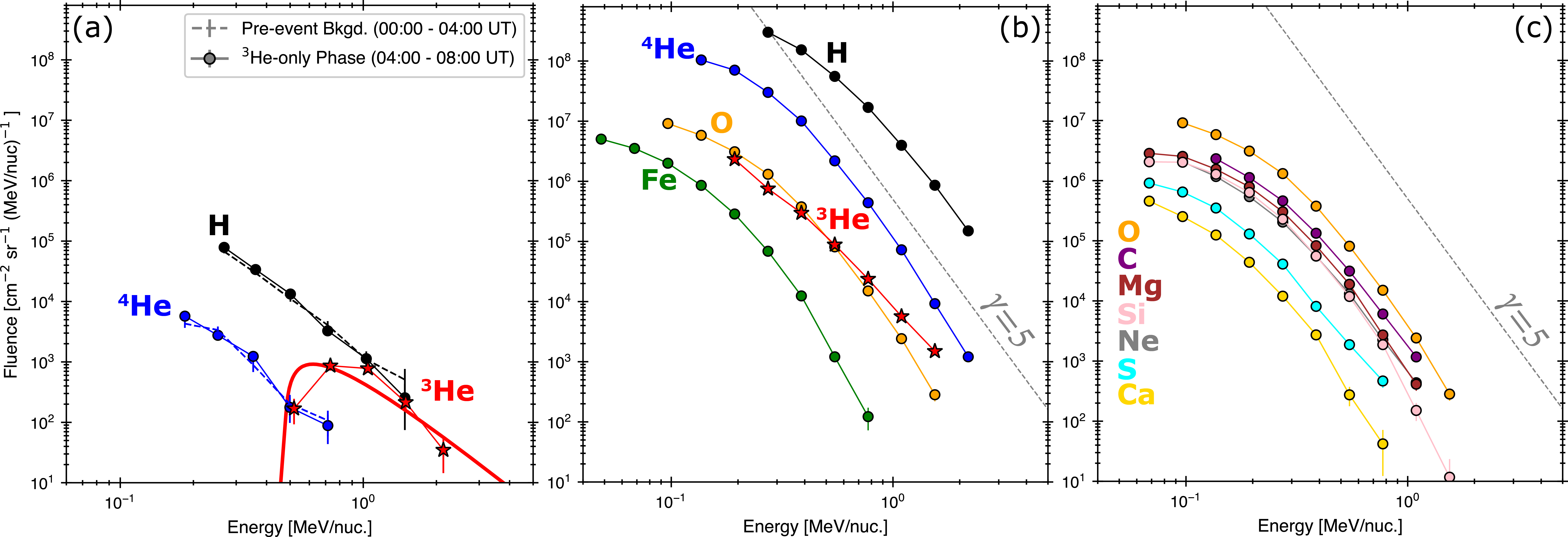}
\caption{(a) Fluence spectra of H, \textsuperscript{3}He, and \textsuperscript{4}He during the \textsuperscript{3}He-only phase of the SEP event. The H and \textsuperscript{4}He enhancements are remnants from the preevent background, which are shown as dashed lines. The solid red line represents the modeled \textsuperscript{3}He spectrum. (b) Fluence spectra for major ions of the entire SEP event. The dashed gray line shows \(\gamma = 5\). (c) Same as (b) but for minor ions including O for reference.}
\label{fig:8}
\end{figure*}

\begin{table}
\caption{Spectral fitting results for the May 16, 2025 SEP event.}
\label{tab:spectra}
\centering
\begin{tabular}{lccc}
\hline\hline
Ion species & $\gamma_{\rm Lo}$ & $E_B$ (MeV/nuc) & $\gamma_{\rm Hi}$ \\
\hline
H & $0.33\pm0.32$ & $0.193\pm0.030$ & $4.18\pm0.29$ \\
$^3$He$^{a}$ & $3.31\pm0.10$ & -- & -- \\
$^4$He & -- & $0.106\pm0.015$ & $5.01\pm0.49$ \\
C & $0.64\pm0.12$ & $0.116\pm0.007$ & $4.51\pm0.11$ \\
O & $0.12\pm0.07$ & $0.096\pm0.003$ & $4.88\pm0.14$ \\
Ne & $0.56\pm0.10$ & $0.102\pm0.006$ & $4.53\pm0.15$ \\
Mg & -- & $0.089\pm0.013$ & $5.01\pm0.92$ \\
Si & -- & $0.088\pm0.017$ & $5.83\pm2.06$ \\
S & -- & $0.064\pm0.009$ & $4.46\pm0.41$ \\
Ca & $0.64\pm0.14$ & $0.076\pm0.006$ & $5.99\pm0.82$ \\
Fe & -- & $0.053\pm0.004$ & $5.49\pm0.48$ \\
\hline
\end{tabular}
\tablefoot{$^{a}$ Fit to a single power law.}
\end{table}

We present the full event fluence for the H, \textsuperscript{3}He, \textsuperscript{4}He, O, Fe in Fig. 8b, and C, Ne, Mg, Si, S, Ca in Fig. 8c, highlighting several important spectral features. Most notably, \textsuperscript{3}He exhibits a markedly different spectral form than all other species. While the other species exhibit a spectral rollover below the 0.5 MeV/nuc energy range, \textsuperscript{3}He exhibits a single power law distribution across the measured energy range. Fitting a power law to the \textsuperscript{3}He fluence spectrum, we obtained the aforementioned best-fit spectral index of \(\gamma = 3.31 \pm 0.10\). In contrast, Fe, which is typically enriched in \textsuperscript{3}He-rich SEP events, exhibits spectral properties similar to those of the other species. This spectral similarity, together with its distinct arrival behavior relative to \textsuperscript{3}He, suggests the observed Fe population is predominantly associated with the CME-driven SEP event rather than the jet-associated event.

The energy spectra of the species other than \textsuperscript{3}He are particularly steep (\(\gamma = 5\)), quite uncommon for gradual SEP events in this energy range. For comparison, \citet{Desai2016SPECTRAL} reported an average O spectral index of \(\left\langle \gamma_{O} \right\rangle = 1.2 \pm 0.6\) below 1 MeV/nuc. The characteristic spectral rollover in this event occurs at substantially lower energies than typically observed in gradual SEP events (see \citealp{Cohen2005Heavy,Desai2016SPECTRAL}). We fit each species' energy spectra using the Band functional form (\citealp{Band1993BATSE,Desai2016SPECTRAL}), a continuous and differentiable spectral distribution characterized by low- and high-energy power law indices, \(\gamma_{Lo}\) and \(\gamma_{Hi}\), and a characteristic break energy, \(E_{B}\). The resulting fit parameters are provided in Table 1. Due to available energy coverage, we omitted \(\gamma_{Lo}\) whose fractional uncertainties exceed unity, focusing our interpretation on the high-energy spectral index, \(\gamma_{Hi}\), and the break energy, \(E_{B}\).

\section{Discussion}

\subsection{The ambient coronal origin of Fe}

Spectral rollovers in gradual SEP events are commonly associated with limitations on the maximum attainable energy during shock acceleration, arising from finite acceleration times, ion escape, and evolving shock properties \citep{Ellison1985Shock,Channok2005Finite,Giacalone2005Particle}. The energy-per-nucleon at which the energy spectrum breaks, \(E_{B}\), has been shown to depend on the ion charge-to-mass ratio \citep{Cohen2005Heavy,Mewaldt2005Proton,Allegrini2008Evidence} as \(E_{B} \propto {(Q/M)}^{\alpha}\), where \(\alpha\) ranges from 0.2 -- 2 depending on shock geometry (see \citealp{Li2009SHOCK} and references therein). Fig. 9a shows the best-fit spectral break energy of each species as a function of Q/M for the May 16, 2025 SEP event. We inferred ion charge states from the fiasco package in Python \citep{Barnes2026fiasco} which uses the CHIANTI charge-state equilibrium tables compiled from various studies (see \citealp{Mazzotta1998Ionization} and references therein) assuming typical coronal temperatures of 1 MK. Our best-fit power law to the observed spectral breaks yields an \(\alpha = 0.7 \pm 0.06\). Impulsive seed contribution is often identified by (1) enhanced Fe/O at higher energies and (2) spectral similarity to \textsuperscript{3}He, which is not observed.

Fig. 9b shows the Fe and O spectral break energies for the May 16, 2025 SEP event compared with that from a survey of 46 gradual SEP events observed by ACE/ULEIS \citep{Desai2016SPECTRAL}. Unlike the typical break energies in the survey, the May 16, 2025 break energies are exceptionally low. Their spectral breaks occur well below 0.32 -- 0.45 MeV/nuc, suggesting this gradual SEP event is weaker than those from Desai et al. (2016). The other event in Fig. 9b with low spectral breaks occurred on August 18, 2013 with \(E_{B,Fe} = 0.10\) and \(E_{B,O} = 0.14\) as measured by ACE/ULEIS. Using publicly available ACE/ULEIS measurements, we measured the Fe/O abundance ratio of the August 18, 2013 SEP event at 0.32 -- 0.45 MeV/nuc, and we find that Fe/O = 0.051 $\pm$ 0.003, aligning with the May 16, 2025 SEP event's Fe/O = 0.044 $\pm$ 0.002.

Combining the results from our spectral and compositional analyses, we conclude that the observed Fe population is predominantly associated with the CME-driven gradual SEP event, likely originating from ambient coronal seed material rather than the jet-associated impulsive population. The exceptionally low spectral break energies of the H -- Fe ions may reflect finite shock acceleration times, producing spectral rollovers at energies below the 0.32 -- 0.45 MeV/nuc interval we used to calculate abundance ratios. Due to their Q/M dependence, the spectral rollovers suppress the Si--Fe intensities more strongly than O within this energy range, producing the anomalously low Si/O -- Fe/O abundance ratios observed in Fig. 7b. These low-energy spectral breaks also contribute to the unusually steep spectral slopes observed below 1 MeV/nuc. Also, Fig. 2 shows that SO/SIS did not capture the initial high-energy dispersive onsets of the non-\textsuperscript{3}He species, potentially underestimating their high-energy fluences and producing softer event-integrated spectra. Overall, the anomalously low Si/O--Fe/O abundance ratios can be explained by low-energy Q/M-dependent spectral rollovers associated with SEP acceleration and transport, without requiring an intrinsically Si--Fe-depleted seed population.

\begin{figure}[t]
\centering
\includegraphics[width=0.9\columnwidth]{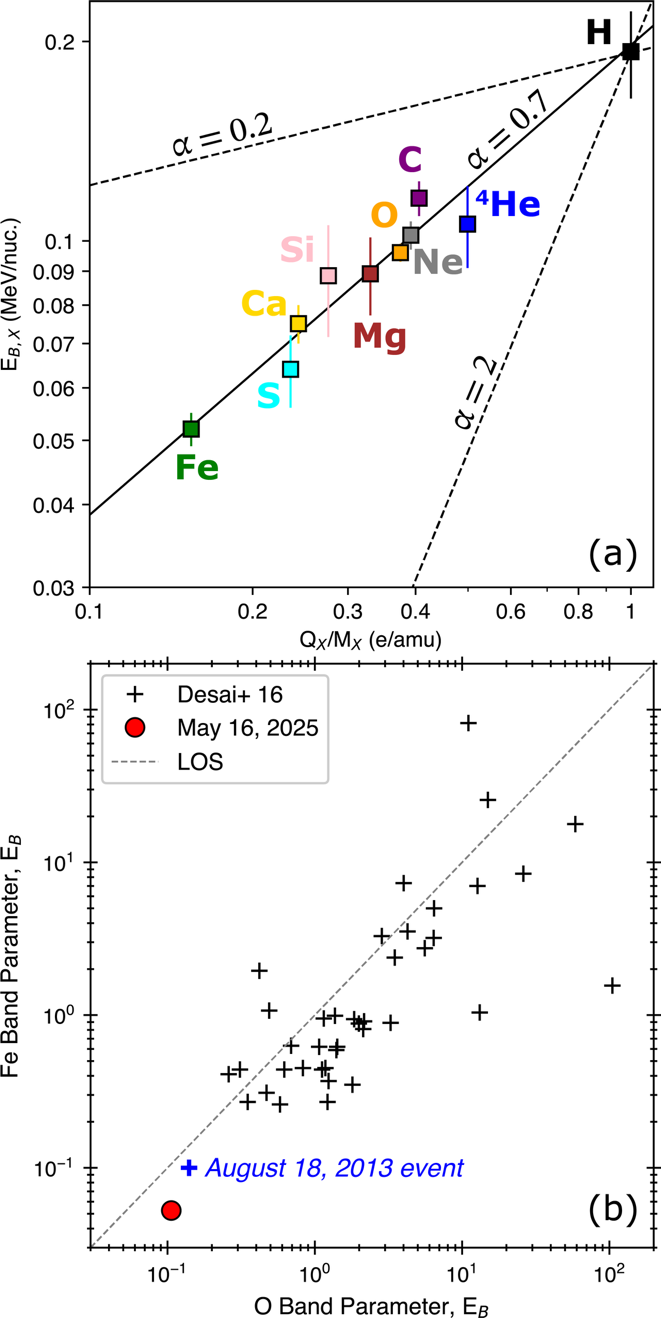}
\caption{(a) Spectral break energy, E\textsubscript{B}, as a function of Q/M assuming a 1 MK source temperature. The best-fit power law of \(\alpha = 0.7\) is shown as a solid black line, while the bounds of \(\alpha = 0.2 - 2\) are shown as dashed black lines. (b) Comparison of the Fe and O Band parameters from the May 16, 2025 SEP event in this work and the Desai et al. (2016) spectral survey. The blue cross represents the August 18, 2013 event in Desai et al. (see Sect. 4.1).}
\label{fig:9}
\end{figure}

\subsection{The jet-associated \textsuperscript{3}He-rich composition}

During the May 16, 2025 SEP event, \textsuperscript{3}He was the only ion species to exhibit a measurable intensity enhancement above the preevent background for several hours prior to the arrival of the gradual SEP population. Because \textsuperscript{3}He-rich SEP events are frequently accompanied by substantial enhancements in H, \textsuperscript{4}He, and heavy ions, this observation is quite puzzling. The temporal separation between the early \textsuperscript{3}He enhancement and the later-arriving gradual SEP population provides an opportunity to constrain the composition of the jet-associated population. To quantify its unusual composition, we normalized the typical \textsuperscript{3}He-rich SEP abundances reported by \citet{Mason2004Abundances} to the observed \textsuperscript{3}He fluence integrated over May 16, 2025, 04:00 -- 17, 16:00 UT (Fig. 10). We find that a \textsuperscript{3}He-rich SEP event with typical composition would produce Fe fluences comparable to, and even exceeding, the total Fe fluence observed during event. The absence of a corresponding early Fe enhancement therefore suggests that the jet-associated population was exceptionally \textsuperscript{3}He-dominated, with substantially depleted \textsuperscript{4}He -- Fe abundances relative to the typical \textsuperscript{3}He-rich SEP event.

\begin{figure}[t]
\centering
\includegraphics[width=\columnwidth]{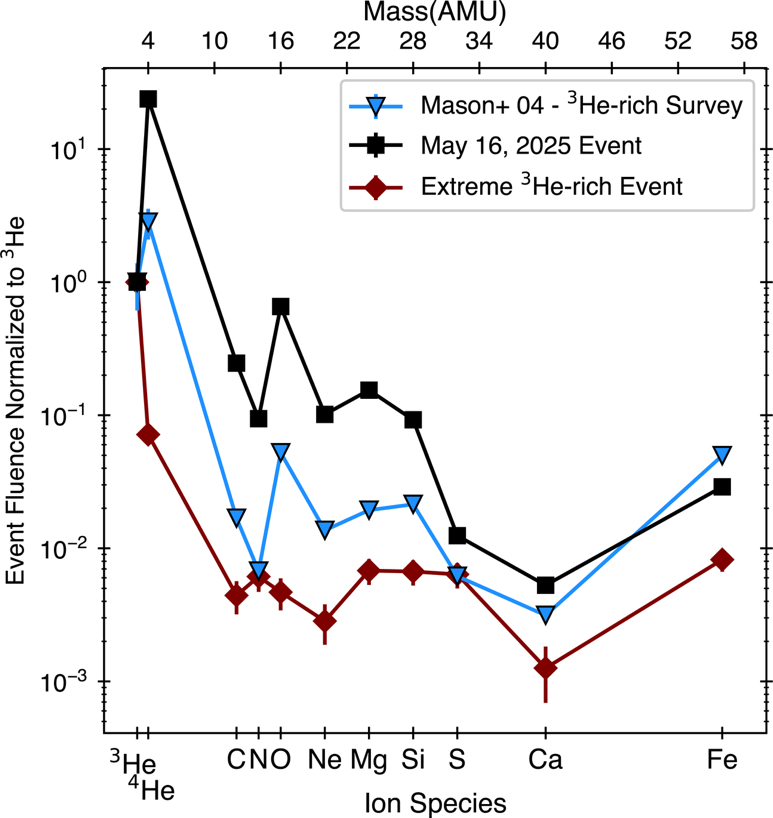}
\caption{Event fluences normalized to \textsuperscript{3}He. (black) Event in this study. (blue) Survey-average of \textsuperscript{3}He-rich events from \citet{Mason2004Abundances} (dark red) Extreme \textsuperscript{3}He-rich event \#46 from \citet{Kouloumvakos2025Solar}.}
\label{fig:10}
\end{figure}

\begin{figure}[t]
\centering
\includegraphics[width=\columnwidth]{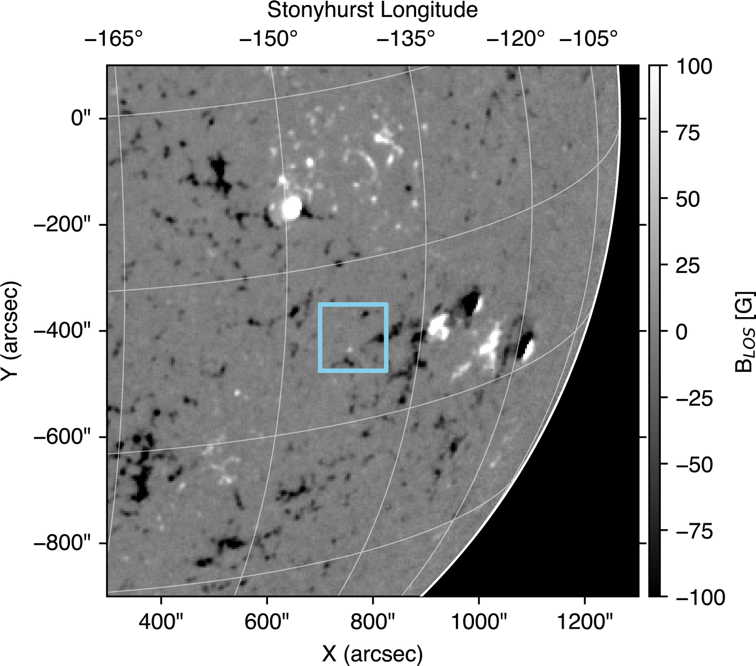}
\caption{SO/PHI FDT magnetogram image on May 16, 2025, 03:20 UT just before the SEP-associated type III radio burst. The blue rectangle is the EUV jet source region, whose magnetically weak field may be driving the high \textsuperscript{3}He/\textsuperscript{4}He abundance ratio.}
\label{fig:11}
\end{figure}

Can it really be the case that the jet-associated event produces measurable enhancements in only \textsuperscript{3}He and no other species? Recall in Sect. 4.4, the \textsuperscript{3}He-only phase composition was calculated to be \textsuperscript{3}He/\textsuperscript{4}He = 36.3 $\pm$ 21.3 at 0.5--5 MeV/nuc, with no \textsuperscript{4}He counts detected between 0.75--5 MeV/nuc. Extreme \textsuperscript{3}He-rich SEP events were also reported in previous work. \citet{Ho20193He} report four \textsuperscript{3}He-rich periods with no measurable \textsuperscript{4}He intensity increases (see also \citealp{Bucik2025Origin}). In a survey of 57 \textsuperscript{3}He-rich SEP events, \citet{Kouloumvakos2025Solar} identify five events observed by SO/SIS with extremely high \textsuperscript{3}He/C-Fe abundance ratios (\textsuperscript{3}He/C-Fe \textgreater{} 25) compared with the typical values (\textsuperscript{3}He/C-Fe \textless{} 5). Fig. 10 includes the composition of this survey's event \#46 occurring on August 27, 2023. Unlike the typical \textsuperscript{3}He-rich SEP event composition, the extreme \textsuperscript{3}He-rich event \#46 is depleted in all \textsuperscript{4}He -- Fe species; \textsuperscript{3}He is over two orders-of-magnitude more abundant than C -- Fe, and over one order-of-magnitude more abundant than \textsuperscript{4}He. Such an extremely \textsuperscript{3}He-enriched impulsive population could contribute substantial \textsuperscript{3}He to the overall SEP population while contributing negligibly to the total heavy ion content, possibly explaining the absence of an impulsive heavy ion signature in the SEP abundances and spectra over this interval.

The physical processes governing \textsuperscript{3}He enrichments in impulsive SEP events remain an active topic of debate, and we explored how the jet-associated event could produce such extreme \textsuperscript{3}He enrichments. We consider the analysis of \citet{Liu2006Stochastic} modeling the \textsuperscript{3}He and \textsuperscript{4}He acceleration via stochastic acceleration in solar flares. In this framework, \textsuperscript{3}He is preferentially accelerated through resonant plasma wave interactions. Under relatively weak turbulence conditions, \textsuperscript{3}He acceleration remains efficient while \textsuperscript{4}He acceleration is suppressed. Increasing turbulence levels enhances \textsuperscript{4}He acceleration, thereby decreasing the resulting \textsuperscript{3}He/\textsuperscript{4}He abundance ratio (see also \citealp{Mason20243He}). The authors extend this analysis to the total magnetization of the plasma (similar to plasma beta) and report that weakly magnetized plasma also yields larger \textsuperscript{3}He/\textsuperscript{4}He abundances. 

While we cannot directly measure the turbulence levels in the jet-associated event, we can remotely measure the magnetic field strength at the jet source as a proxy for total magnetization. Recently, \citet{Bucik2025Origin} surveyed \textsuperscript{3}He-rich SEP events with atypical compositions and report that the surveyed events with the highest \textsuperscript{3}He/\textsuperscript{4}He originated in weaker magnetic source regions, anchored into the quiet Sun rather than into large active region boundaries. Fig. 11 shows the SO/PHI line-of-sight magnetogram taken at the time of the May 16, 2025 EUV jet observation, and the light blue box encompasses the jet's source region (from Fig. 4b). Notably, the source region is magnetically weak, with \(B_{LOS} < 100\ G\) for all enclosed pixels. It neighbors a small active region compared to typical SEP-producing active regions, aligning with the source region characteristics of extremely \textsuperscript{3}He-rich SEP events reported by \citet{Bucik2025Origin}. Although the photospheric magnetic field strength does not directly constrain turbulence conditions or the extent of magnetization of the plasma, these measurements do support the hypothesis that the EUV jet in the May 16, 2025 SEP event produced an unusually \textsuperscript{3}He-dominated SEP population as the early \textsuperscript{3}He-only observations suggest.

\section{Conclusion}

On May 16, 2025, SO/SIS observed an unusual gradual SEP event characterized by (1) early \textsuperscript{3}He arrival times despite a single dispersive profile, (2) exceptionally low Si/O-Fe/O abundances between 0.32 -- 0.45 MeV/nuc despite a significant \textsuperscript{3}He enrichment, and (3) steep \(\gamma \approx 5\) spectral indices below 1 MeV/nuc. The peculiar composition and disconnected arrival times warranted further analysis, and the main findings are summarized below:

\begin{itemize}
\item
  Solar source observations reveal both a filament eruption and an EUV jet occurring within approximately 10 minutes of one another, suggesting a nearly simultaneous CME-associated SEP event and a jet-associated \textsuperscript{3}He-rich SEP event.
\\
\item
  WSA--ENLIL models suggest that the acceleration regions of the CME eruption and EUV jet are located on different magnetic polarity sectors, with the jet population matching the polarity at SO, suggesting favorable magnetic connectivity with the spacecraft. Transport across the HCS may influence the arrival of the CME-associated SEP population (Figs. 5 and 6). This scenario provides a plausible explanation for the early \textsuperscript{3}He arrival despite all species sharing a common velocity dispersion relationship (Fig. 3).
\\  
\item
  The \textsuperscript{3}He energy spectrum exhibits a single power law form, while the \textsuperscript{4}He - Fe energy spectra exhibit double power law forms with Q/M-dependent spectral rollovers, consistent with common shock-associated acceleration processes separate from \textsuperscript{3}He (Figs. 8 and 9). These spectral differences, combined with the absence of \textsuperscript{4}He - Fe during the \textsuperscript{3}He-only phase, present strong evidence that the measured heavy ion population is predominantly associated with the CME-driven shock while \textsuperscript{3}He is primarily associated with the EUV jet.
\\
\item
  The absence of measurable early enhancements in species other than \textsuperscript{3}He suggests that the jet-associated population itself possessed an atypical composition -- one that is dominated by \textsuperscript{3}He with relatively weak H -- Fe enhancements. As a result, the jet-associated event had a negligible contribution to the total heavy ion content of the observed SEP event, allowing the shock-accelerated population to retain spectra and composition characteristic of gradual SEP events.
\\
\item
  The depleted Si/O - Fe/O within the 0.32 -- 0.45 MeV/nuc interval can be simply explained by the anomalously low spectral break energies in the CME-associated SEP event rather than an intrinsically depleted Si -- Fe seed population.
\end{itemize}

Finally, we remark that our observations contribute to emerging picture that the \textsuperscript{3}He/\textsuperscript{4}He abundance ratio in \textsuperscript{3}He-rich SEP events depends on magnetic properties of their solar source regions. Both the May 16, 2025 SEP event in this work and several extreme \textsuperscript{3}He-rich SEP events examined in \citet{Bucik2025Origin} appear to originate from source regions with weak photospheric magnetic fields. \citet{Mason20243He} also noted that smaller SEP events in their study exhibited larger-than-average \textsuperscript{3}He/\textsuperscript{4}He abundance ratios, while \citet{Bucik2021Temperature} reported decreasing \textsuperscript{3}He/\textsuperscript{4}He with increasing source temperature. Together, these observations motivate a dedicated statistical study combining \textsuperscript{3}He-rich SEP composition measurements with magnetic field and temperature diagnostics of the solar source regions. Such a study would be most useful in establishing whether these relationships are physically connected.

\begin{acknowledgements}
Solar Orbiter post-launch work at Southwest Research Institute is supported by NASA Contract 80GSFC25CA035. The Suprathermal Ion Spectrograph (SIS) is a European facility instrument funded by ESA under contract number SOL.ASTR.CON.00004. We thank ESA and NASA for their support of Solar Orbiter and other missions whose data were used in this letter. We acknowledge the NASA Community Coordinated Modeling Center (CCMC) for providing computational resources and the WSA--ENLIL+Cone simulation through its Runs-on-Request system (run ID: Samuel\_Hart\_092526\_SH\_1). We also acknowledge the developers of the WSA and ENLIL models. RCA and MAD also acknowledge support by NASA grant 80NSSC24K0908. Finally, MAD acknowledges partial support from 80NSSC25K7687.
\end{acknowledgements}

\bibliographystyle{aa}
\bibliography{references}
\end{document}